\documentclass[aps,prc,preprint,superscriptaddress,nofootinbib,floatfix]{revtex4-2}
\usepackage{amsmath,amssymb,bm}
\usepackage{graphicx}
\usepackage{xcolor}
\newcommand{\nuc}[2]{$^{#1}$#2}
\newcommand{\pair}[3]{$^{#1}$#2-$^{#1}$#3}
\newcommand{\mb}{\langle\hat m\rangle}
\newcommand{\ph}[2]{#1$p$#2$h$}

\usepackage{siunitx}

\begin{document}

\title{The island of inversion in the mirror probed by mirror energy differences}

\author{Dae Ik Kim}
\email{dikim@pusan.ac.kr}
\affiliation{Department of Physics, Pusan National University, Busan 46241, Korea}
\affiliation{Center for Exotic Nuclear Studies, Institute for Basic Science, Daejeon 34126, Korea}
\author{Masaaki Kimura}
\email{masaaki.kimura@ribf.riken.jp}
\affiliation{RIKEN Nishina Center, Wako, Saitama 351-0198, Japan}
\author{Chang-Hwan Lee}
\affiliation{Department of Physics, Pusan National University, Busan 46241, Korea}
\author{Youngman Kim}
\affiliation{Center for Exotic Nuclear Studies, Institute for Basic Science, Daejeon 34126, Korea}

\date{\today}

\begin{abstract}
  The island of inversion in the proton-rich mirror nuclei, around $Z=20$, is little known, because these nuclei lie beyond the proton drip line.
  We study it through the mirror energy differences (MEDs) of five mirror pairs with $A=27$--31, calculated with antisymmetrized molecular dynamics.
  The MED is found to decrease linearly with the change in the number of nucleons in the $pf$ shell from the ground state, by about 0.6~MeV per nucleon.
  The promoted nucleons enlarge the proton radius of the proton-rich nucleus through the extended $pf$ orbits and the stronger deformation, and hence reduce its Coulomb energy.
  As a result, the intruder states are lowered in the proton-rich nuclei: on the neutron-rich side, \nuc{27}{Ne} and \nuc{29}{Na} are outside or at the edge of the island, but in their mirror nuclei, \nuc{27}{Cl} and \nuc{29}{Ar}, the intruder states are predicted at or near the ground state.
  Thus, the border of the island of inversion in the mirror may be extended.
\end{abstract}

\maketitle

\section{Introduction}\label{sec:intro}

The $N=20$ island of inversion is one of the best-known examples of shell evolution in neutron-rich nuclei~\cite{Otsuka:2001,Sorlin:2008,Otsuka:2020}.
In the Ne, Na, and Mg isotopes with $N\approx20$, the $N=20$ shell closure breaks down, and intruder configurations with neutrons promoted to the $pf$ shell dominate the ground states, accompanied by strong quadrupole deformation~\cite{Thibault:1975,Huber:1978,Detraz:1979,GuillemaudMueller:1984,Motobayashi:1995,Campi:1975,Poves:1987,Warburton:1990,Fukunishi:1992,Utsuno:1999,Caurier:2014,Kimura:2002,Kimura:2011}.
Around the island, normal and intruder configurations with different numbers of promoted nucleons, such as \ph{1}{1}, \ph{2}{2}, and \ph{3}{3} configurations, coexist at low excitation energies~\cite{Kimura:2007,Wimmer:2010,Heyde:2011,Nishibata:2017,Nishibata:2019}.

If the nuclear force were charge symmetric and the Coulomb interaction were absent, the same island would appear in the mirror nuclei with $Z\approx20$.
Its actual extent, however, is not known.
These proton-rich nuclei lie beyond the proton drip line, and only a few of their levels have been observed as resonances~\cite{Mukha:2015fst,Mukha:2018,Grigorenko:2018,Xu:2017bet,Kostyleva:2019dao}.
Whether the island is mirror symmetric is thus an open question.

The mirror energy difference (MED), the difference in excitation energy between analog states in mirror nuclei, offers a way to address this question~\cite{Bentley2007PPNP}.
MEDs arise mainly from the Coulomb interaction, with a smaller contribution from the charge-symmetry breaking of the nuclear force~\cite{Nolen:1969,Bentley2007PPNP}.
Because the Coulomb energy depends on the size of the charge distribution, the MED is large for states whose configuration gives a radius different from that of the ground state.
A classic example is the Thomas-Ehrman shift: the $1/2^+$ state of $^{13}$N lies about 0.7~MeV below its analog in $^{13}$C, because the $s$-wave proton is spatially extended and feels a weaker Coulomb repulsion~\cite{Ehrman:1951,Thomas:1952}.
Near and beyond the proton drip line, such large MEDs even change the level order.
The ground-state spins of $^{16}$N and $^{16}$F differ~\cite{Stefan:2014,Michel:2022}, and in $^{36}$Ca-$^{36}$S, the $0^+_2$ state with two nucleons promoted to the $pf$ shell has an MED of about $-0.5$~MeV and lies below the $2^+_1$ state in $^{36}$Ca~\cite{Valiente-Dobon:2018frm,Lalanne:2022pzu}.
Around the island of inversion, the intruder states have larger radii and stronger deformation than the normal ones, and they are therefore expected to be lowered in the proton-rich nuclei.

In a previous study, we investigated the \pair{29}{Mg}{Cl} pair with the antisymmetrized molecular dynamics plus generator coordinate method (AMD+GCM)~\cite{Kim:2026}.
We found that the \ph{1}{1} intruder $3/2^-$ and $7/2^-$ states have MEDs of about $-0.6$~MeV, and assigned them to the observed resonances of \nuc{29}{Cl} at 0.5 and 1.1~MeV.

\begin{figure}
  \includegraphics[width=0.6\columnwidth]{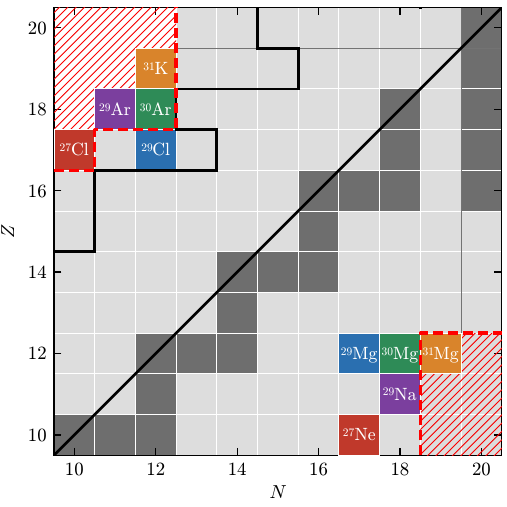}
  \caption{\label{fig:chart}The five mirror pairs studied in this work, with the members of a pair filled with the same color.
    Light gray squares are nuclei listed in AME2020~\cite{Wang:2021xhn}. The thick step line shows the proton drip line.
    The hatched regions bordered by the red dashed lines mark the island of inversion and that in the mirror nuclei suggested in this work.
  }
\end{figure}

In this paper, we extend the previous study to five mirror pairs with $A=27$--31, \pair{29}{Mg}{Cl}, \pair{27}{Ne}{Cl}, \pair{29}{Na}{Ar}, \pair{30}{Mg}{Ar}, and \pair{31}{Mg}{K}, from the edge to the interior of the island of inversion (Fig.~\ref{fig:chart}).
We calculate the spectra and MEDs of these pairs and evaluate the number of nucleons in the $pf$ shell of each state.
We find that the MED decreases linearly with the change in the number of nucleons in the $pf$ shell from the ground state, by about 0.6~MeV per nucleon in all five pairs.
Inside the island of inversion, the MED makes the intruder ground state even more stable, and outside the island, it pulls the intruder states down.
We also add the calculated MEDs to the measured levels of the neutron-rich nuclei to predict the spectra of the proton-rich nuclei.
In \nuc{27}{Cl} and \nuc{29}{Ar}, the intruder states are predicted at or near the ground state, although their mirror nuclei, \nuc{27}{Ne} and \nuc{29}{Na}, are outside or at the edge of the island.
The border of the island of inversion may therefore be extended in the mirror nuclei.

This paper is organized as follows.
Section~\ref{sec:framework} describes the theoretical framework.
Section~\ref{sec:results} presents the spectra of the five pairs.
Section~\ref{sec:discussion} discusses the origin of the linear rule and how the rule extends the island of inversion in the mirror nuclei.
Section~\ref{sec:summary} summarizes this work.

\section{Theoretical Framework}\label{sec:framework}

Here, we summarize the AMD+GCM framework, which is the same as in Ref.~\cite{Kim:2026}.
The Hamiltonian consists of the kinetic energy, the Gogny D1S interaction~\cite{Decharge:1980,BERGER1991365}, and the Coulomb interaction, with the center-of-mass kinetic energy removed.
Since the D1S interaction is isospin symmetric, charge-symmetry breaking arises only from the Coulomb interaction.
The isospin-breaking components of the nuclear force, which contribute to MEDs at the level of several tens of keV~\cite{Bentley2015PRC,Lenzi2020PRC}, are neglected.
The proton-rich nuclei studied here are unbound, and we describe them within the bound-state approximation, because the low-lying resonances are narrow, owing to the Coulomb and centrifugal barriers.

\subsection{AMD wave function}\label{sec:amd}

The intrinsic AMD wave function is a Slater determinant of single-particle Gaussian wave packets~\cite{KANADAENYO2003497,Kimura:2003uf,KanadaEnyo:2012,Kimura:2016dku},
\begin{align}
  \Phi_{\rm int}   & =\frac{1}{\sqrt{A!}}\det\left\{\varphi_i(\bm r_j)\right\},                                                                    \\
  \varphi_i(\bm r) & =\prod_{\sigma=x,y,z}\left(\frac{2\nu_\sigma}{\pi}\right)^{1/4}e^{-\nu_\sigma\left(r_\sigma-Z_{i\sigma}\right)^2}\chi_i\xi_i,
  \label{eq:amd}
\end{align}
where $\chi_i$ is the spin wave function and $\xi_i$ the proton or neutron isospin wave function.
For a given parity $\pi$, the parity-projected state is
\begin{align}
  \Phi^{\pi}_{\rm int}=\hat P^{\pi}\Phi_{\rm int},\qquad \hat P^{\pi}=\frac{1+\pi\hat P_r}{2},
\end{align}
where $\hat P_r$ is the parity operator.
The centroids $\bm Z_i$, the spin wave functions $\chi_i$ and the widths $\nu_\sigma$ are optimized by the energy variation of $\Phi^{\pi}_{\rm int}$ under a constraint on the quadrupole deformation parameter $\beta$.
Thus, different particle-hole configurations in the $sd$-$pf$ shell appear at different $\beta$.

\subsection{Angular momentum projection and GCM}\label{sec:gcm}

The parity-projected states obtained at different $\beta_i$ are projected onto eigenstates of the total angular momentum and superposed,
\begin{align}
  \Psi^{J\pi}_{M}=\sum_{Ki}f^{J\pi}_{Ki}\,\hat P^{J}_{MK}\Phi^{\pi}_{\rm int}(\beta_i),
  \label{eq:gcm}
\end{align}
where $\hat P^{J}_{MK}$ is the angular-momentum projection operator.
The amplitudes $f^{J\pi}_{Ki}$ and the energies $E$ are obtained by solving the Hill--Wheeler equation~\cite{Hill1953hweq,Griffin:1957},
\begin{align}
  \sum_{K'i'}\left(H^{J\pi}_{Ki,K'i'}-E\,N^{J\pi}_{Ki,K'i'}\right)f^{J\pi}_{K'i'}=0,
  \label{eq:hw}
\end{align}
with the Hamiltonian and norm kernels
\begin{align}
  H^{J\pi}_{Ki,K'i'} & =\langle\Phi^{\pi}_{\rm int}(\beta_i)|\hat H\hat P^{J}_{KK'}|\Phi^{\pi}_{\rm int}(\beta_{i'})\rangle, \\
  N^{J\pi}_{Ki,K'i'} & =\langle\Phi^{\pi}_{\rm int}(\beta_i)|\hat P^{J}_{KK'}|\Phi^{\pi}_{\rm int}(\beta_{i'})\rangle.
\end{align}

As in Ref.~\cite{Kim:2026}, the GCM basis of each nucleus consists of its own optimized states and those of its mirror partner with the proton and neutron labels interchanged.
The model spaces of the two nuclei are therefore mapped onto each other by the proton-neutron interchange, so that the difference between the two spectra comes only from the Coulomb interaction, not from a difference of the model spaces.

\subsection{Number of particle-hole excitations}\label{sec:m}

To quantify the configuration of a GCM state, we evaluate the number of nucleons promoted to the $pf$ shell.
For the proton-rich nucleus with $Z$ protons, we define the one- and two-body parity operators,
\begin{equation}
  \hat\pi=\sum_{i=1}^{Z}\hat p_i ,\qquad
  \hat\Pi=\sum_{i<j}^{Z}\hat p_i\hat p_j=\frac{\hat\pi^{2}-Z}{2},
\end{equation}
where $\hat p_i$ is the parity operator acting on the $i$-th proton.
Thus, $\hat\pi$ counts the protons in positive-parity orbits minus those in negative-parity orbits, and $\hat\Pi$ gives the fluctuation of $\pi$.
Assuming that the $0s$ and $0p$ shells are filled and that the other protons occupy only the $sd$ and $pf$ shells, the eigenvalue of $\hat\pi$ is $Z-12-2m$ for $m$ protons in the $pf$ shell.
Thus, the number of protons in the $pf$ shell and its standard deviation are given by
\begin{equation}
  \hat m=\frac{Z-12-\hat\pi}{2},\qquad
  \sigma_m=\frac12\sqrt{2\langle\hat\Pi\rangle+Z-\langle\hat\pi\rangle^{2}} .
  \label{eq:mhat}
\end{equation}
For the neutron-rich nucleus, the same quantities are evaluated for the neutrons, with $Z$ replaced by $N$.
The matrix elements of $\hat\pi$ and $\hat\Pi$ are given in Appendix~\ref{app:parity}.

\section{Spectra of the five mirror pairs}\label{sec:results}

In this section, we discuss the MEDs of the five pairs, grouped by $N(Z)=17$ (Sec.~\ref{sec:n17}), 18 (Sec.~\ref{sec:n18}), and 19 (Sec.~\ref{sec:n19}).
To define the MED, each calculated state of the neutron-rich nucleus must be paired with its mirror state in the proton-rich nucleus.
For this, we regard two states as mirror states if they have the same $J^\pi$ and similar values of $\mb$, which is the mean number of nucleons occupying the $pf$ shell defined by Eq.~(\ref{eq:mhat}).
This identifies the mirror states uniquely, except for the two $7/2^-$ states of \pair{31}{Mg}{K} discussed in Sec.~\ref{sec:n19}.
Then the MED of a pair of mirror states is given as
\begin{equation}
  \mathrm{MED}=E^{\text{p-rich}}_{x}-E^{\text{n-rich}}_{x},
  \label{eq:med}
\end{equation}
where both excitation energies are measured from the ground state of the neutron-rich nucleus and its mirror state.
A negative MED means that the state is lower in the proton-rich nucleus.

\begin{figure*}
  \includegraphics[width=\textwidth]{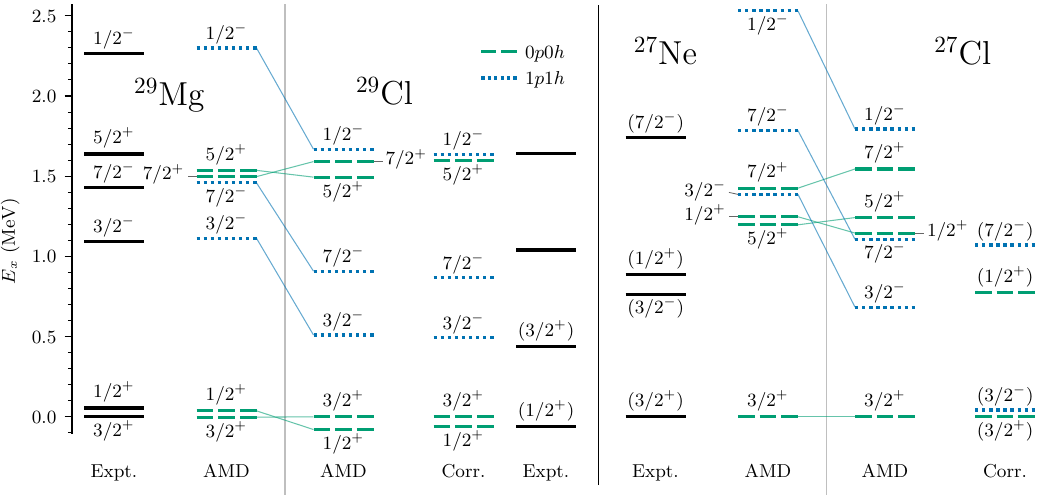}
  \caption{\label{fig:n17}Spectra of the mirror pairs with $N(Z)=17$, \pair{29}{Mg}{Cl} and \pair{27}{Ne}{Cl}.
    In each panel, the left half shows the measured (Expt.) and calculated (AMD) spectra of the neutron-rich nucleus, and the right half the calculated, corrected (Corr., Eq.~(\ref{eq:pred})) and measured spectra of the proton-rich nucleus.
    Measured levels are black solid lines, and the others are distinguished by color and line style according to the configuration.
    Measured levels are from Refs.~\cite{Basunia:2011,Basunia:2012,Basunia:2024,Chen:2022,Matta:2019yak,Brown:2012zza,Mukha:2015fst,Xu:2017bet}, and parentheses mark tentative assignments.}
\end{figure*}

\begin{figure*}
  \includegraphics[width=\textwidth]{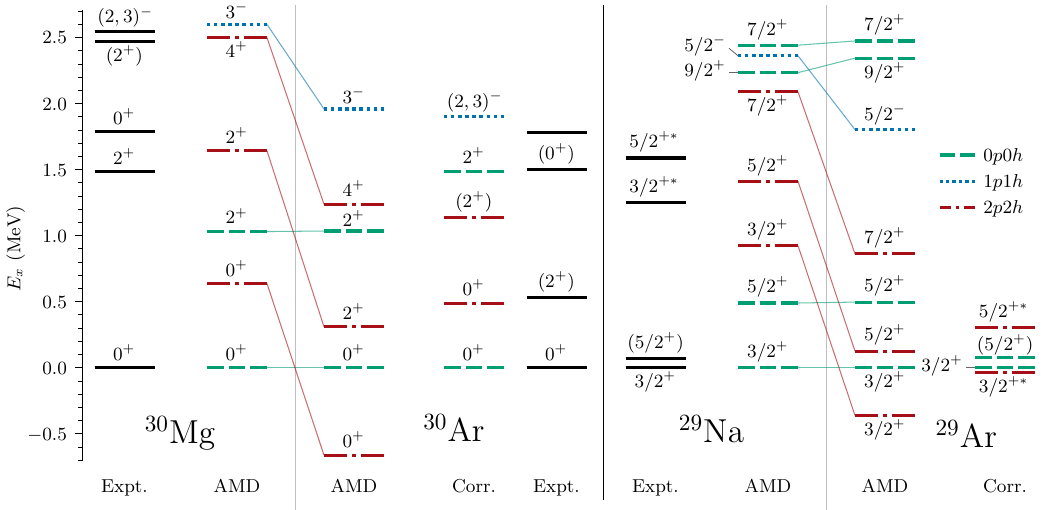}
  \caption{\label{fig:n18}Same as Fig.~\ref{fig:n17}, but for the pairs with $N(Z)=18$, \pair{30}{Mg}{Ar} and \pair{29}{Na}{Ar}.
    An asterisk marks the assumed assignment of the \nuc{29}{Na} levels at 1249 and 1588~keV (Sec.~\ref{sec:n18}).
    The measured levels of \nuc{30}{Ar} are from Refs.~\cite{Xu:2017bet,Basunia:2024}.}
\end{figure*}

\begin{figure}
  \includegraphics[width=0.6\columnwidth]{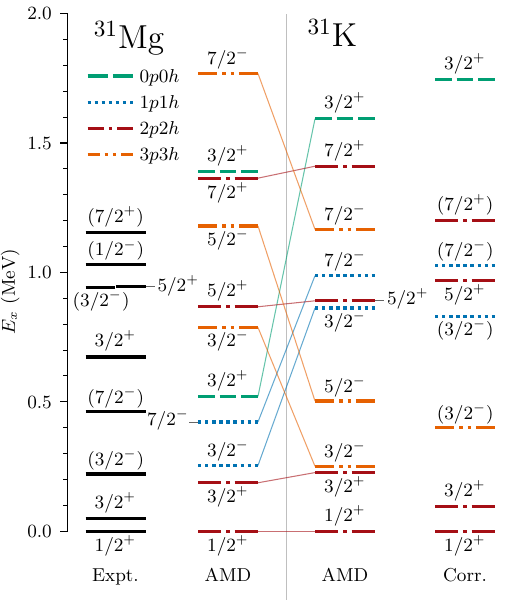}
  \caption{\label{fig:n19}Same as Fig.~\ref{fig:n17}, but for the pair with $N(Z)=19$, \pair{31}{Mg}{K}, below 2~MeV.  }
\end{figure}

The calculated MED also gives a way to predict the spectra of the proton-rich nuclei.
We add the calculated MED to the measured excitation energy of the neutron-rich nucleus,
\begin{equation}
  E^{\text{p-rich}}_{x,\rm corr}=E^{\text{n-rich}}_{x,\rm exp}+\mathrm{MED}_{\rm AMD},
  \label{eq:pred}
\end{equation}
and refer to the result as the corrected spectrum.
The corrected spectrum is expected to be more reliable than the calculated one, because the deviation of the calculated excitation energies arising from the nuclear interaction is almost the same in the two mirror states and largely cancels in Eq.~(\ref{eq:med}).

\subsection{$N(Z)=17$: \pair{29}{Mg}{Cl} and \pair{27}{Ne}{Cl}}\label{sec:n17}

In both pairs, positive-parity \ph{0}{0} states and negative-parity \ph{1}{1} intruder states coexist at low excitation energy (Fig.~\ref{fig:n17}).
The \ph{1}{1} states have MEDs of $-600$ to $-700$~keV and hence lie lower in the proton-rich nuclei.

The \pair{29}{Mg}{Cl} pair has been discussed in Ref.~\cite{Kim:2026}, and the present calculation gives essentially the same result, which we summarize here.
The calculation reproduces the measured spectrum of \nuc{29}{Mg} well.
The \ph{0}{0} states $3/2^+$ and $1/2^+$ are members of the $K^\pi=1/2^+$ ground band with $\beta\simeq0.25$, whereas the \ph{1}{1} $3/2^-$ and $7/2^-$ states are more strongly deformed with $\beta\simeq0.4$.
Because of the stronger deformation, the proton radius of the \ph{1}{1} states in \nuc{29}{Cl} is larger by nearly 0.1~fm than that of the \ph{0}{0} states, which reduces the Coulomb energy of the \ph{1}{1} states.
As a result, the \ph{1}{1} states have MEDs of about $-600$~keV and lie lower in \nuc{29}{Cl}.
Based on this result, we proposed assignments of the observed levels of \nuc{29}{Cl} different from those of Ref.~\cite{Mukha:2015fst}: the ground-state resonance is an unresolved doublet of the nearly degenerate $1/2^+$ and $3/2^+$ states, the first excited state at 0.5~MeV is the \ph{1}{1} $3/2^-$ state rather than the $3/2^+$ state, and the resonance at 1.1~MeV~\cite{Xu:2017bet} is the \ph{1}{1} $7/2^-$ state.

The \pair{27}{Ne}{Cl} pair has a similar structure to \pair{29}{Mg}{Cl}: the \ph{0}{0} states $3/2^+$, $1/2^+$ and $5/2^+$ and the \ph{1}{1} states $3/2^-$, $7/2^-$ and $1/2^-$ coexist at low excitation energy.
The \ph{0}{0} states have $\beta\simeq0.25$, whereas the \ph{1}{1} states are more strongly deformed, with $\beta\simeq0.4$.
As in \nuc{29}{Cl}, the \ph{1}{1} states have MEDs of about $-700$~keV and lie lower in \nuc{27}{Cl}.

The measured spectrum of \nuc{27}{Ne} consists of the ground state, the states at 765 and 885~keV~\cite{Basunia:2011,Obertelli:2006wlh,Terry:2006} and the unbound state at 1.74~MeV~\cite{Brown:2012zza}.
They are tentatively assigned to $3/2^+$, $3/2^-$, $1/2^+$ and $7/2^-$, respectively.
The calculation agrees with the $3/2^+$ ground state and with the $7/2^-$ state at 1.74~MeV.
Below 1~MeV, however, the calculation yields no excited state, and the candidates for the two observed states are the \ph{0}{0} $5/2^+$, $1/2^+$ and $7/2^+$ states and the \ph{1}{1} $3/2^-$ state.
Adopting these spin-parity assignments, we obtain the corrected spectrum of \nuc{27}{Cl} from the measured spectrum of \nuc{27}{Ne} with Eq.~(\ref{eq:pred}) (see Table~\ref{tab:pred} in Appendix~\ref{app:corr} for the energies used).
In the corrected spectrum of \nuc{27}{Cl}, the $3/2^-$ state lies only 40~keV above the $3/2^+$ ground state.
We therefore predict that the \ph{0}{0} $3/2^+$ and \ph{1}{1} $3/2^-$ states of \nuc{27}{Cl} form a nearly degenerate ground-state doublet.
No level of \nuc{27}{Cl} has been observed yet~\cite{Mukha:2018}, and experimental information is needed to test this prediction.

\subsection{$N(Z)=18$: \pair{30}{Mg}{Ar} and \pair{29}{Na}{Ar}}\label{sec:n18}

In the pairs with $N(Z)=18$, the \ph{2}{2} configuration appears in addition to the \ph{0}{0} and \ph{1}{1} configurations (Fig.~\ref{fig:n18}).
The positive-parity \ph{0}{0} and \ph{2}{2} states appear at low excitation energy, whereas the negative-parity \ph{1}{1} states lie higher.
The \ph{2}{2} states have MEDs of about $-1.3$~MeV, twice as large as those of the \ph{1}{1} states, and hence they come down to the energy region of the \ph{0}{0} states in the proton-rich nuclei.

In \nuc{30}{Mg}, the \ph{0}{0} ground state and $2^+$ state coexist with the \ph{2}{2} $0^+$, $2^+$ and $4^+$ states.
The \ph{0}{0} states have $\beta\simeq0.2$, whereas the \ph{2}{2} states are more strongly deformed, with $\beta\simeq0.5$.
The MED of the \ph{0}{0} $2^+$ state is almost zero.

The measured spectrum of \nuc{30}{Mg} consists of the $0^+$ ground state, the $2^+$ state at 1483~keV, the $0^+$ state at 1788~keV~\cite{Schwerdtfeger:2009}, and the states at 2468 and 2543~keV tentatively assigned to $(2^+)$ and $(2,3)^-$~\cite{Basunia:2024}.
The calculated excitation energies are lower than the measured ones, by about 1~MeV for the \ph{2}{2} states.
The main reason is that the present AMD framework does not fully describe the pairing correlations, which leaves the \ph{0}{0} ground state underbound.
In the corrected spectrum of \nuc{30}{Ar}, the \ph{2}{2} $0^+$ state lies at 0.49~MeV, below the \ph{0}{0} $2^+$ state.
We therefore propose that the lowest excited level of \nuc{30}{Ar}, observed at 0.53(22)~MeV with a tentative $(2^+)$ assignment~\cite{Xu:2017bet,Basunia:2024}, is this $0^+$ state.
\nuc{30}{Ar} may thus be close to, or even inside, the island of inversion.
The two higher observed levels~\cite{Xu:2017bet,Basunia:2024} are candidates for the $2^+$ states with \ph{0}{0} and \ph{2}{2} configurations or the negative-parity \ph{1}{1} state.

The \pair{29}{Na}{Ar} pair shows the same features as \pair{30}{Mg}{Ar}: the \ph{0}{0} and \ph{2}{2} states coexist, and the latter have MEDs of about $-1.3$~MeV.
In \nuc{29}{Na}, the states at about 1.2 and 1.6~MeV have been suggested to be the \ph{2}{2} $3/2^+$ and $5/2^+$ states, and the ground state already contains a sizable intruder component.
\nuc{29}{Na} is thus at the edge of the island of inversion~\cite{Tripathi:2004uj,Utsuno:2004}.
In the corrected spectrum of \nuc{29}{Ar}, whose ground state is unknown~\cite{Mukha:2018}, the \ph{2}{2} $3/2^+$ state comes down to the energy of the \ph{0}{0} $3/2^+$ state.
\nuc{29}{Ar} is thus likely to be deeper inside the island of inversion than \nuc{29}{Na}.

\subsection{$N(Z)=19$: \pair{31}{Mg}{K}}\label{sec:n19}

In the \pair{31}{Mg}{K} pair, all four configurations, from \ph{0}{0} to \ph{3}{3}, coexist at low excitation energy (Fig.~\ref{fig:n19}).
\nuc{31}{Mg} lies well inside the island of inversion, and its ground state is the \ph{2}{2} intruder state~\cite{Neyens:2005zz,Kimura:2007}.
As in the other pairs, the deformation increases with the number of promoted nucleons, from the \ph{0}{0} to the \ph{3}{3} states, and the MED follows it.
Note that the MED is now measured from a \ph{2}{2} ground state, not from a \ph{0}{0} state, and this changes its behavior.
The \ph{2}{2} states have MEDs close to zero.
The \ph{1}{1} and \ph{0}{0} states, which have fewer nucleons in the $pf$ shell than the ground state, have positive MEDs of about $+0.6$ and $+1.1$~MeV, whereas the \ph{3}{3} states, which have more, have negative MEDs of about $-0.6$~MeV.

\nuc{31}{Mg} is well described by the calculation.
Many of its particle-hole states have been identified experimentally~\cite{Neyens:2005zz,Mach:2005,Chen:2022}, and the calculation reproduces them within a few hundred keV, except for the $(1/2^-)$ state at 1.03~MeV, which is calculated 1.1~MeV higher.
In the corrected spectrum of \nuc{31}{K}, the \ph{0}{0} and \ph{1}{1} states move up and the \ph{3}{3} states move down, so that the \ph{3}{3} $3/2^-$ state lies below the \ph{1}{1} $3/2^-$ state, in the reverse order of \nuc{31}{Mg}.
\nuc{31}{K} thus lies even deeper inside the island of inversion than \nuc{31}{Mg}.
In \nuc{31}{K}, only the ground state and broad resonances at several MeV have been observed through three-proton decay~\cite{Kostyleva:2019dao}.

Finally, we remark that the $7/2^-$ states of \nuc{31}{K} show an interesting effect of the MEDs.
In \nuc{31}{Mg}, the two $7/2^-$ states have nearly pure configurations, with $\mb\simeq1.0$ and 3.0 and small $\sigma_m$, and their energy difference is 1.35~MeV (Table~\ref{tab:pred}).
In \nuc{31}{K}, the positive MED of the \ph{1}{1} state and the negative MED of the \ph{3}{3} state bring the two states close to each other, and induce mixing between them.
As a result, both $7/2^-$ states of \nuc{31}{K} have $\mb\simeq2$ and a large $\sigma_m\simeq1$ (Table~\ref{tab:pred}), which indicates that the \ph{1}{1} and \ph{3}{3} configurations mix almost equally.
For these two states, $\mb$ does not identify the mirror partners, and we tentatively pair them in the order of energy.
Because of this mixing, their MEDs do not follow the linear trend discussed in Sec.~\ref{sec:discussion}.

\section{Discussion}\label{sec:discussion}

In Sec.~\ref{sec:results}, we have shown that the MED becomes more negative as the number of nucleons promoted to the $pf$ shell increases.
In this section, we discuss this trend quantitatively, using all 68 pairs of mirror states with $E_x\le4$~MeV.
As the variable to characterize the MED, we use the change in the number of protons in the $pf$ shell,
\begin{equation}
  \delta\mb=\mb_{\rm ex}-\mb_{\rm g.s.},
  \label{eq:delta}
\end{equation}
where $\mb_{\rm ex}$ and $\mb_{\rm g.s.}$ are the values of Eq.~(\ref{eq:mhat}) for an excited state and the ground state of the proton-rich nucleus.\footnote{As for the MED, the ground state of the proton-rich nucleus here means the mirror state of the neutron-rich ground state. In \nuc{29}{Cl}, \nuc{29}{Ar} and \nuc{30}{Ar}, this state is not the lowest one in the calculation.}

\begin{figure}
  \includegraphics[width=0.6\columnwidth]{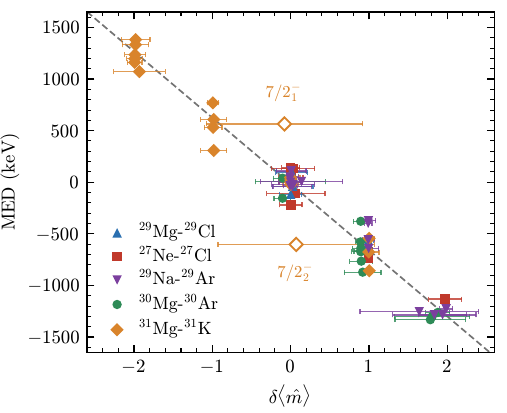}
  \caption{\label{fig:medm}MED against $\delta\mb$ (see text) for the 68 pairs of mirror states.
    Horizontal bars show $\sigma_m$.
    Open symbols mark the mixed $7/2^-$ states of \nuc{31}{K}.
    The dashed line is a least-squares fit to the other 66 states, with a slope of $-642$~keV per promoted nucleon.}
\end{figure}

Figure~\ref{fig:medm} shows the MEDs against $\delta\mb$.
The MED is linearly correlated with $\delta\mb$, with a slope of about $-0.6$~MeV per promoted nucleon, except for the two $7/2^-$ states of \nuc{31}{K} (open symbols).
This means that each nucleon promoted to the $pf$ shell lowers the state by about 0.6~MeV in the proton-rich nucleus.
The correlation holds even for \pair{31}{Mg}{K}, whose ground state is the \ph{2}{2} intruder state.
In this pair, the \ph{0}{0} and \ph{1}{1} states have fewer protons in the $pf$ shell than the ground state, and hence they have negative $\delta\mb$ and positive MEDs.
Thus, inside the island of inversion, the MED pushes the normal states up and makes the intruder ground state even more stable.
Outside the island, by contrast, the MED pulls the intruder states down toward the ground state.
We therefore conjecture that this rule holds in general, and that the border of the island of inversion is extended in the mirror nuclei.

The two $7/2^-$ states of \nuc{31}{K} deviate from the correlation, because the \ph{1}{1} and \ph{3}{3} configurations mix almost equally in these states (Sec.~\ref{sec:n19}).
Their large $\sigma_m\simeq1$ shows that the number of protons in the $pf$ shell fluctuates strongly, and for such strongly mixed states, $\delta\mb$ no longer characterizes the MED.

\begin{figure}
  \includegraphics[width=0.6\columnwidth]{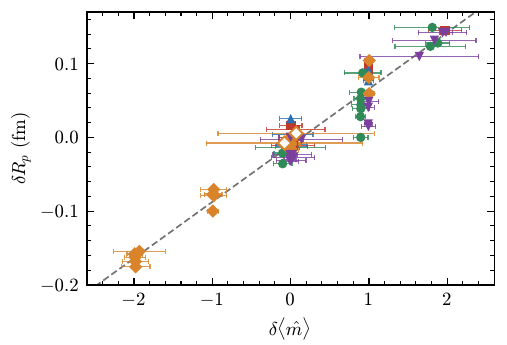}
  \caption{\label{fig:r2m}Change $\delta R_p$ of the rms point-proton radius of the proton-rich state against $\delta\mb$.
    Symbols are as in Fig.~\ref{fig:medm}.
    The dashed line is a least-squares fit to the 66 states other than the two $7/2^-$ states of \nuc{31}{K}, with a slope of 0.077~fm per promoted nucleon.}
\end{figure}

The correlation in Fig.~\ref{fig:medm} originates from the proton radius.
The MED comes from the Coulomb energy, which decreases as the proton radius increases, as shown for \pair{29}{Mg}{Cl} in Ref.~\cite{Kim:2026}.
Figure~\ref{fig:r2m} shows that the change in the rms point-proton radius $\delta R_p$, defined in the same way as $\delta\mb$, increases linearly with $\delta\mb$, by about 0.08~fm per promoted nucleon.
This increase comes mainly from two sources.
First, the $pf$ orbits have a larger radius than the $sd$ orbits, because they belong to a higher major shell.
Second, the states with more promoted nucleons are more strongly deformed~\cite{Warburton:1990,Caurier:2014,Kimura:2007} (Appendix~\ref{app:corr}).
The deformation enlarges the radius~\cite{BohrMottelson}, as observed in the enhanced reaction cross sections of the Ne and Mg isotopes in the island of inversion~\cite{Takechi:2012,Minomo:2012,Sumi:2012,Watanabe:2014}.
Thus, the MED probes not only the proton radius, but also the number of nucleons promoted to the $pf$ shell and the deformation.

\section{Summary}\label{sec:summary}

We have calculated the MEDs of five mirror pairs near and inside the $N=20$ island of inversion with the AMD+GCM framework.
The MED decreases linearly with the change in the number of nucleons in the $pf$ shell from the ground state, by about 0.6~MeV per nucleon.
The promoted nucleons enlarge the proton radius of the proton-rich nucleus through the larger $pf$ orbits and the stronger deformation, and hence reduce its Coulomb energy.
Thus, the MED probes not only the proton radius, but also the number of promoted nucleons and the deformation.

The linear decrease of the MED favors the intruder states in the proton-rich nuclei.
Inside the island, the MED pushes the normal states up and makes the intruder ground state even more stable.
Outside the island, the MED pulls the intruder states down toward the ground state.
Therefore, the border of the island of inversion may be extended in the mirror nuclei.

We have also predicted the spectra of the proton-rich nuclei by adding the calculated MEDs to the measured levels of the neutron-rich nuclei.
In \nuc{27}{Cl} and \nuc{29}{Ar}, the intruder states are predicted at or near the ground state, although their mirror nuclei are outside or at the edge of the island.
The lowest excited level of \nuc{30}{Ar} is likely to be an intruder $0^+$ state.
\nuc{31}{K} lies even deeper inside the island than \nuc{31}{Mg}, and its two lowest $3/2^-$ states are in the reverse order of those in \nuc{31}{Mg}.
Experimental information on the low-lying states of these proton-rich nuclei is needed to test these predictions.

\begin{acknowledgments}
  D.I.K. and C.-H.L. were supported by the National Research Foundation of Korea (NRF) grant funded by the Korean government (No.~RS-2023-NR076639).
  M.K. acknowledges the support from Grant-in-Aid for Scientific Research (No.~JP26K00703).
  This work was supported in part by the Institute for Basic Science, Korea (IBS-R031-D1) and by the National Research Foundation of Korea funded by Ministry of Science and ICT (RS-2024-00436392).
  D.I.K. was supported by the Hyundai Motor Chung Mong-Koo Foundation.
\end{acknowledgments}

\appendix
\section{Matrix elements of the parity operators}\label{app:parity}

For two AMD states $\Phi$ and $\Phi'$, we define the overlap matrices of the proton single-particle states,
\begin{equation}
  b_{ij}=\langle\varphi_i|\hat R\,\varphi'_j\rangle,\qquad
  \bar b_{ij}=\langle\varphi_i|\hat p\,\hat R\,\varphi'_j\rangle,
\end{equation}
where $\hat R=\hat R(\Omega)$ is the rotation in the angular-momentum projection, $\hat p$ is the single-particle parity operator, and the indices run over the $Z$ protons.
The matrices $b^{(n)}$ and $\bar b^{(n)}$ of the neutrons are defined in the same way.
Then the matrix elements of $\hat\pi$ and $\hat\Pi$ are
\begin{align}
  \langle\Phi|\hat\pi\hat R|\Phi'\rangle         & =\det b\,\det b^{(n)}\sum_{ij}b^{-1}_{ji}\,\bar b_{ij},                                                                       \\
  \langle\Phi|\hat\pi\hat R\hat P_r|\Phi'\rangle & =\det\bar b\,\det\bar b^{(n)}\sum_{ij}\bar b^{-1}_{ji}\,b_{ij},                                                               \\
  \langle\Phi|\hat\Pi\hat R|\Phi'\rangle         & =\frac{\det b\,\det b^{(n)}}{2}\sum_{ijkl}b^{-1}_{ki}\,b^{-1}_{lj}\left(\bar b_{ik}\bar b_{jl}-\bar b_{il}\bar b_{jk}\right), \\
  \langle\Phi|\hat\Pi\hat R\hat P_r|\Phi'\rangle & =\frac{\det\bar b\,\det\bar b^{(n)}}{2}\sum_{ijkl}\bar b^{-1}_{ki}\,\bar b^{-1}_{lj}\left(b_{ik}b_{jl}-b_{il}b_{jk}\right).
\end{align}
For the parity-projected states, the matrix element of $\hat O=\hat\pi$ or $\hat\Pi$ is $\langle\Phi|\hat O\hat R\hat P^{\pi}|\Phi'\rangle=\left(\langle\Phi|\hat O\hat R|\Phi'\rangle+\pi\langle\Phi|\hat O\hat R\hat P_r|\Phi'\rangle\right)/2$.
The expectation values in the GCM state of Eq.~(\ref{eq:gcm}) then follow with the amplitudes $f^{J\pi}_{Ki}$, in the same way as the energy.

\section{Properties of the mirror states}\label{app:corr}

\begin{figure}
  \includegraphics[width=0.6\columnwidth]{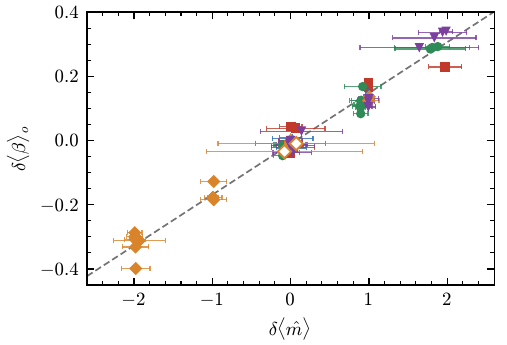}
  \caption{\label{fig:app}Change $\delta\langle\beta\rangle_o$ of the deformation of the proton-rich state, Eq.~(\ref{eq:beta}), against $\delta\mb$.
    Symbols are as in Fig.~\ref{fig:medm}.
    The dashed line is a least-squares fit to the 66 states other than the two $7/2^-$ states of \nuc{31}{K}, with a slope of 0.16 per promoted nucleon.}
\end{figure}

Table~\ref{tab:pred} lists the calculated and measured states of the five mirror pairs, from which the corrected spectra in Figs.~\ref{fig:n17}--\ref{fig:n19} follow with Eq.~(\ref{eq:pred}).
The deformation of a GCM state $\Psi$ in Table~\ref{tab:pred} is defined as the average of the deformations $\beta_i$ of the basis states weighted by their overlap with $\Psi$,
\begin{equation}
  \langle\beta\rangle_o=\frac{\sum_i O_i\,\beta_i}{\sum_i O_i},\qquad
  O_i=\left|\langle\hat P^{J}_{MK}\Phi^{\pi}_{\rm int}(\beta_i)|\Psi\rangle\right|^2 .
  \label{eq:beta}
\end{equation}
Figure~\ref{fig:app} shows that its change $\delta\langle\beta\rangle_o$, defined in the same way as $\delta\mb$, increases linearly with $\delta\mb$.

\begin{table*}
  \caption{\label{tab:pred}Calculated and measured states of the five mirror pairs.
    Each row gives a pair of mirror states: the state of the neutron-rich nucleus on the left and its mirror state of the proton-rich nucleus on the right.
    The columns give the mean number $\mb$ of nucleons in the $pf$ shell and its standard deviation $\sigma_m$, the calculated and measured excitation energies, the deformation $\langle\beta\rangle_o$ of Eq.~(\ref{eq:beta}), and the root-mean-square radii $R_p$ and $R_n$ of the point-proton and point-neutron distributions.
    Excitation energies, in MeV, are measured from the ground state of the neutron-rich nucleus and its mirror state, and radii are in fm.
    Parentheses mark tentative assignments and an asterisk the assumed assignment of the \nuc{29}{Na} levels (Sec.~\ref{sec:n18}).
    The last row of \pair{31}{Mg}{K} is the \ph{3}{3} $7/2^-$ state, which has no measured counterpart and is listed for the discussion in Sec.~\ref{sec:n19}.}
  \sisetup{round-mode = places, round-precision = 2}
  \footnotesize
  \setlength{\tabcolsep}{2.5pt}
  \begin{tabular}{ll rrrr *{3}{S[table-format=1.2, round-mode=places, round-precision=2]} c rrrr *{3}{S[table-format=1.2, round-mode=places, round-precision=2]}}
    \hline\hline
                        &             & \multicolumn{7}{c}{Neutron-rich nucleus} &              & \multicolumn{7}{c}{Proton-rich nucleus}                                                                                                                                                           \\
    \cline{3-9}\cline{11-17}
    Pair                & $J^\pi$     & {$\mb$}                                  & {$\sigma_m$} & {$E_{x,\rm AMD}$}                       & {$E_{x,\rm exp}$} & {$\beta$} & {$R_p$} & {$R_n$} &  & {$\mb$} & {$\sigma_m$} & {$E_{x,\rm AMD}$} & {$E_{x,\rm exp}$}   & {$\beta$} & {$R_p$} & {$R_n$} \\
    \hline
    $^{29}$Mg-$^{29}$Cl & $3/2^{+}$   & 0.0                                      & 0.1          & 0.00                                    & 0                 & 0.241     & 3.060   & 3.187   &  & 0.0     & 0.1          & 0.00              & --                  & 0.244     & 3.191   & 3.064   \\
                        & $1/2^{+}$   & 0.0                                      & 0.1          & 0.04                                    & 0.06              & 0.244     & 3.060   & 3.186   &  & 0.0     & 0.1          & $-$0.08           & 0                   & 0.253     & 3.217   & 3.084   \\
                        & $3/2^{-}$   & 1.0                                      & 0.0          & 1.11                                    & 1.09              & 0.385     & 3.094   & 3.265   &  & 1.0     & 0.0          & 0.51              & 0.5(1)              & 0.392     & 3.274   & 3.103   \\
                        & $7/2^{-}$   & 1.0                                      & 0.1          & 1.47                                    & 1.43              & 0.375     & 3.082   & 3.251   &  & 1.0     & 0.1          & 0.91              & $1.1^{+0.2}_{-0.3}$ & 0.382     & 3.268   & 3.097   \\
                        & $5/2^{+}$   & 0.0                                      & 0.2          & 1.53                                    & 1.64              & 0.245     & 3.058   & 3.188   &  & 0.0     & 0.3          & 1.49              & --                  & 0.251     & 3.195   & 3.066   \\
                        & $1/2^{-}$   & 1.0                                      & 0.0          & 2.30                                    & 2.27              & 0.387     & 3.099   & 3.272   &  & 1.0     & 0.0          & 1.67              & --                  & 0.394     & 3.283   & 3.110   \\
    \hline
    $^{27}$Ne-$^{27}$Cl & $(3/2^{+})$ & 0.0                                      & 0.1          & 0.00                                    & 0                 & 0.220     & 2.953   & 3.181   &  & 0.0     & 0.1          & 0.00              & --                  & 0.224     & 3.185   & 2.958   \\
                        & $(3/2^{-})$ & 1.0                                      & 0.0          & 1.41                                    & 0.77              & 0.387     & 2.995   & 3.266   &  & 1.0     & 0.0          & 0.68              & --                  & 0.398     & 3.280   & 3.009   \\
                        & $(1/2^{+})$ & 0.0                                      & 0.2          & 1.25                                    & 0.89              & 0.254     & 2.962   & 3.189   &  & 0.1     & 0.4          & 1.14              & --                  & 0.262     & 3.196   & 2.967   \\
                        & $(7/2^{-})$ & 1.0                                      & 0.1          & 1.78                                    & 1.74              & 0.378     & 2.986   & 3.255   &  & 1.0     & 0.1          & 1.12              & --                  & 0.390     & 3.270   & 2.999   \\
    \hline
    $^{29}$Na-$^{29}$Ar & $3/2^{+}$   & 0.0                                      & 0.2          & 0.00                                    & 0                 & 0.195     & 3.020   & 3.213   &  & 0.0     & 0.1          & 0.00              & --                  & 0.194     & 3.251   & 3.052   \\
                        & $(5/2^{+})$ & 0.0                                      & 0.2          & 0.49                                    & 0.07              & 0.197     & 3.030   & 3.228   &  & 0.1     & 0.5          & 0.50              & --                  & 0.223     & 3.248   & 3.043   \\
                        & $3/2^{+*}$  & 2.0                                      & 0.3          & 0.92                                    & 1.25              & 0.529     & 3.104   & 3.383   &  & 1.9     & 0.3          & $-$0.36           & --                  & 0.530     & 3.393   & 3.113   \\
                        & $5/2^{+*}$  & 2.0                                      & 0.2          & 1.41                                    & 1.59              & 0.528     & 3.102   & 3.381   &  & 1.9     & 0.5          & 0.13              & --                  & 0.513     & 3.383   & 3.108   \\
    \hline
    $^{30}$Mg-$^{30}$Ar & $0^{+}$     & 0.1                                      & 0.5          & 0.00                                    & 0                 & 0.229     & 3.071   & 3.222   &  & 0.1     & 0.5          & 0.00              & 0                   & 0.223     & 3.255   & 3.097   \\
                        & $2^{+}$     & 0.2                                      & 0.6          & 1.03                                    & 1.48              & 0.225     & 3.082   & 3.239   &  & 0.1     & 0.5          & 1.03              & 1.5                 & 0.215     & 3.241   & 3.087   \\
                        & $0^{+}$     & 1.9                                      & 0.6          & 0.64                                    & 1.79              & 0.503     & 3.135   & 3.353   &  & 1.9     & 0.5          & $-$0.66           & 0.53(22)            & 0.512     & 3.404   & 3.163   \\
                        & $(2^{+})$   & 1.8                                      & 0.6          & 1.64                                    & 2.47              & 0.493     & 3.139   & 3.363   &  & 1.9     & 0.5          & 0.31              & --                  & 0.508     & 3.378   & 3.150   \\
                        & $(2,3)^{-}$ & 1.0                                      & 0.1          & 2.60                                    & 2.54              & 0.326     & 3.099   & 3.284   &  & 1.0     & 0.1          & 1.96              & 1.78(17)            & 0.330     & 3.294   & 3.108   \\
    \hline
    $^{31}$Mg-$^{31}$K  & $1/2^{+}$   & 2.0                                      & 0.1          & 0.00                                    & 0                 & 0.436     & 3.155   & 3.394   &  & 2.0     & 0.1          & 0.00              & 0                   & 0.440     & 3.414   & 3.171   \\
                        & $3/2^{+}$   & 2.0                                      & 0.2          & 0.19                                    & 0.05              & 0.429     & 3.152   & 3.390   &  & 2.0     & 0.1          & 0.23              & --                  & 0.434     & 3.404   & 3.163   \\
                        & $(3/2^{-})$ & 1.1                                      & 0.4          & 0.25                                    & 0.22              & 0.265     & 3.121   & 3.317   &  & 1.0     & 0.2          & 0.86              & --                  & 0.256     & 3.343   & 3.146   \\
                        & $(7/2^{-})$ & 1.0                                      & 0.1          & 0.42                                    & 0.46              & 0.240     & 3.109   & 3.303   &  & 1.9     & 1.0          & 0.99              & --                  & 0.406     & 3.406   & 3.166   \\
                        & $3/2^{+}$   & 0.2                                      & 0.6          & 0.52                                    & 0.67              & 0.174     & 3.084   & 3.267   &  & 0.1     & 0.3          & 1.59              & --                  & 0.128     & 3.259   & 3.080   \\
                        & $(3/2^{-})$ & 3.0                                      & 0.1          & 0.79                                    & 0.94              & 0.557     & 3.181   & 3.455   &  & 3.0     & 0.1          & 0.24              & --                  & 0.564     & 3.473   & 3.196   \\
                        & $5/2^{+}$   & 2.0                                      & 0.1          & 0.87                                    & 0.94              & 0.431     & 3.157   & 3.397   &  & 2.0     & 0.1          & 0.89              & --                  & 0.430     & 3.398   & 3.157   \\
                        & $(1/2^{-})$ & 1.0                                      & 0.1          & 2.15                                    & 1.03              & 0.261     & 3.114   & 3.311   &  & 1.0     & 0.1          & 2.92              & --                  & 0.263     & 3.314   & 3.118   \\
                        & $(7/2^{+})$ & 2.0                                      & 0.2          & 1.36                                    & 1.15              & 0.428     & 3.156   & 3.395   &  & 2.0     & 0.1          & 1.41              & --                  & 0.430     & 3.396   & 3.157   \\
                        & $5/2^{+}$   & 0.0                                      & 0.1          & 1.83                                    & 2.02              & 0.139     & 3.081   & 3.253   &  & 0.0     & 0.1          & 3.03              & --                  & 0.141     & 3.255   & 3.083   \\
                        & $7/2^{-}$   & 3.0                                      & 0.3          & 1.77                                    & --                & 0.554     & 3.176   & 3.449   &  & 2.1     & 1.0          & 1.17              & --                  & 0.430     & 3.419   & 3.172   \\
    \hline\hline
  \end{tabular}
\end{table*}

\bibliography{refs}

\end{document}